# All-Optical Physical Reservoir Computing Across Nine Decades of Time Enabled by Hybrid Perovskite Opto-Ionics

*Philipp Kollenz, Lissy Phung, Moritz Lang, Felix Deschler**

Philipp Kollenz, Lissy Phung, Moritz Lang, Felix Deschler
Physikalisch-Chemisches Institut, Universität Heidelberg; Heidelberg, Germany
E-mail: deschler@uni-heidelberg.de

Funding: German Research Foundation (DFG) through Research Training Group GRK 2948/1 (project number 508754442). German Research Foundation (DFG, project number 701882)

## Abstract

Metal-halide perovskite photoluminescence intensities depend on excitation history, a consequence of opto-ionic processes that are often regarded as instabilities. Here, we show that this history dependence can support full all-optical reservoir computing across an exceptionally wide temporal range. Using a perovskite microcrystal polymer composite as substrate, carrier trapping, defect screening and ionic migration jointly produce photoluminescence dynamics spanning nine orders of magnitude in time, a far broader range than previously reported for physical reservoirs. We describe the reservoir dynamics with a phenomenological model of parallel linear filters followed by a static nonlinearity, and find high-order interactions beyond first- and second-order expansions. The system offers 3.5 bits of transient memory from 10 Hz to 1 MHz and solves the NARMA2 task with an error below $7 \times 10^{-2}$ between 1 - 1000 Hz. Using our model as a digital twin for reservoir evolution, we demonstrate input encoding optimization on benchmark data for spoken-digit recognition, achieving 83% accuracy. Our all-optical inexpensive hardware with exceptional memory bandwidth, together with a full digital model for rapid implementation on any data set, unlocks excited state reservoirs for neuromorphic edge computing.

# 1 Introduction

Data arriving at the edge of a network spans a wide range of characteristic rates, given by the specific environment and application. An acoustic sensor produces features on microsecond timescales, while visual input changes on millisecond- to second timescales. Slower environmental, biological, or physiological signals may evolve over minutes to hours, and many workloads combine multiple timescales.[1,2] Processing such data near the sensor, rather than transmitting it to a central server, reduces latency and energy consumption, and limits the exposure of sensitive information.[3] This objective imposes a specific requirement on neuromorphic processing hardware: it must retain and transform input history across many orders of magnitude in time. Most physical computing substrates do not meet this requirement, because their dynamics are governed by one or a few characteristic times, which restricts the accessible memory window to a comparatively narrow range.[4]

Reservoir computing uses the intrinsic dynamics of a physical system to map input data into a high-dimensional state and trains only a linear readout, which is a computationally inexpensive approach for reaching a globally optimal solution.[5] This is commonly implemented with delay-based schemes in which temporal multiplexing of a single nonlinear node emulates a network of virtual nodes,[6,7] and photonic implementations that use the speed and bandwidth of light to compute at low energy per operation.[8,9] The temporal reach of a physical reservoir is fixed by its substrate, and even systems designed specifically for temporal breadth typically span only a few orders of magnitude in time.[10] Matching the memory of a single reservoir to match the multi-scale structure of edge data therefore remains an open problem.

The complementary features of optical and ionic processes offer an opportunity here: Optical processes are fast and provide large bandwidth but retain little intrinsic memory, so photonic reservoirs typically obtain their slow dynamics from separate components.[11] Ionic transport has the opposite characteristics: it is intrinsically slow but retains information well over seconds to hours. [12,13] A single medium in which optical excitation and ionic motion coexist could therefore provide both the fast transformation and the long-term memory.

Metal-halide perovskites are well suited to this role. In addition to their optoelectronic performance in solar cells, LEDs, photodetectors, and memristors,[14] they exhibit pronounced opto-ionic behavior, in which illumination drives the migration of ionic defects and modifies the optoelectronic response over timescales from microseconds to hours.[15–17] This history shows directly in the photoluminescence (PL), which depends on the prior excitation history of the material.[18] The ion migration that is regarded as an instability in photovoltaic applications can, in this context, serve as a light-driven memory within an optically active emitter. Several recent studies have exploited this property. Composite materials find that ion migration from the perovskite into the surrounding material modulates the PL intensity.[19] Memlumors use a history-dependent PL quantum yield as an all-optical analogue of a memristor and classify optical pulse sequences.[20–22] Application of an electric field using electrolyte contacts achieved combined optical and electronic-ionic data encoding for manipulation of the opto-ionic response.[23]

In this work, we present an all-optical reservoir computing platform based on a composite of perovskite microcrystals embedded in a polymer matrix, in which both input and readout are performed entirely with light. We show that the relaxation processes documented in these materials, ranging from carrier trapping and defect screening at microsecond timescales, to slow ionic migration over hours, are simultaneously accessible within a single device and, together, form a reservoir spanning nine orders of magnitude in time. This range is four orders of magnitude wider than that reported for other photonic or ionic reservoirs.[10,24] We further show that the reservoir is fully described by a compact phenomenological model consisting of a bank of independent linear filters that represent the multi-timescale memory of the material, followed by a static nonlinearity that maps the filtered excitation history onto the instantaneous PL. This nonlinearity includes high-order interactions beyond first- and second-order expansion. The computing platform operates on an inexpensive microcontroller-based device, which demonstrates implementation of a reservoir with fading memory over an exceptionally wide temporal range on accessible hardware. Our report presents hybrid perovskite composites as a practical medium for neuromorphic multi-scale temporal processing at the edge.

# 2 Results

## 2.1 An opto-ionic multi-timescale reservoir edge device

We report an all-optical reservoir computing platform that processes optical input signals across nine orders of magnitude in time, from microseconds to hours, implemented entirely on a microcontroller-based assembly. A schematic of the signal chain is shown in Fig. 1: Input data is encoded by a Raspberry Pi Pico microcontroller as a train of digital excitation pulses whose timing represents the input. The encoded signal is converted to an analogue voltage by an on-board digital-to-analogue converter and drives a blue LED through a current driver. The LED illuminates 330um x 330um at an optical power of 1.1 mW, resulting in an overall intensity of 1.0 $W/cm^2$, and the resulting photoluminescence (PL) is collected by a photodiode. It is then amplified by a transimpedance amplifier, digitized by an analogue-to-digital converter, and returned to the MCU. The internal state of the reservoir is the configuration of carrier populations, trap occupancies, and ion distributions established by the excitation history, and the PL provides an optical readout of that state.[18,20,23] Because the same illumination signal both perturbs the material and generates the PL, a single light source performs both the write and the read operation, and no electrodes are required.

A single photodiode returns one PL value per read-out step, so the high-dimensional feature space required for reservoir computing is constructed in time rather than in space. Following an input, the PL transient is sampled at multiple fixed delays, and these samples act as virtual nodes whose values depend nonlinearly on the excitation history. The dependence of the PL on the internal state is nonlinear, because different radiative and non-radiative processes compete and saturate, and the photophysical state relaxes over a wide range of characteristic times (See Section 2.3). These two properties, a nonlinear high-dimensional projection of the input and a fading memory of its history, are the requirements for reservoir operation.[2]

The active material is a thin film composite of methylammonium lead tribromide ($MAPbBr_3$) microcrystals embedded in a poly(ethylene oxide) (PEO) matrix. $MAPbBr_3$ was chosen for its direct bandgap of approximately 2.3 eV, which matches commercial visible light LED sources, for its high PL quantum yield and for its well-characterized excited state physics,[25–28] which include illumination-driven defect dynamics[29,30] , ion migration[31] , and the influence of these effects on the local PL.[32] The PEO matrix templates crystal growth, producing small, well-dispersed crystals and providing control over crystal size[33] while also improving stability.[34] The resulting films combine the high PL quantum yield of $MAPbBr_3$ microcrystals with pronounced opto-ionic activity, which are both required for multi-timescale reservoir operation.

The wide range of the reservoir dynamics arises from the coexistence of physical processes whose characteristic times span many orders of magnitude (Fig. 1C). On the fastest scales, optical excitation generates electron-hole pairs that thermalize within picoseconds and recombine radiatively over nanoseconds to microseconds, producing the prompt PL.[25] This emission is the mechanism by which the state is read out. The timescales resolved as reservoir memory in the present device begin at approximately one microsecond, set by the bandwidth of the electronics. From microseconds to milliseconds, trapping and detrapping of carriers at native defects, such as bromide vacancies, lattice defects and grain boundaries,[35,36] modulate the PL intensity. [18] On longer timescales, illumination drives the migration of bromide ions toward and away from these sites, progressively altering the local non-radiative recombination rate and therefore the steady-state PL.[31] Illumination also causes formation and healing of these sites.[30] On the slowest scales, from seconds to hours, redistribution of ions produces more persistent changes in the optoelectronic response that relax only gradually in extended dark periods.[37] Because all of these processes act on the same PL observable and respond to the same illumination, a single optical pulse leaves an imprint on the material state across the full range of timescales. This produces the fading memory underpinning reservoir computing over nine decades, as we show below, and allows the effective memory of the reservoir to be adjusted through the illumination protocol.

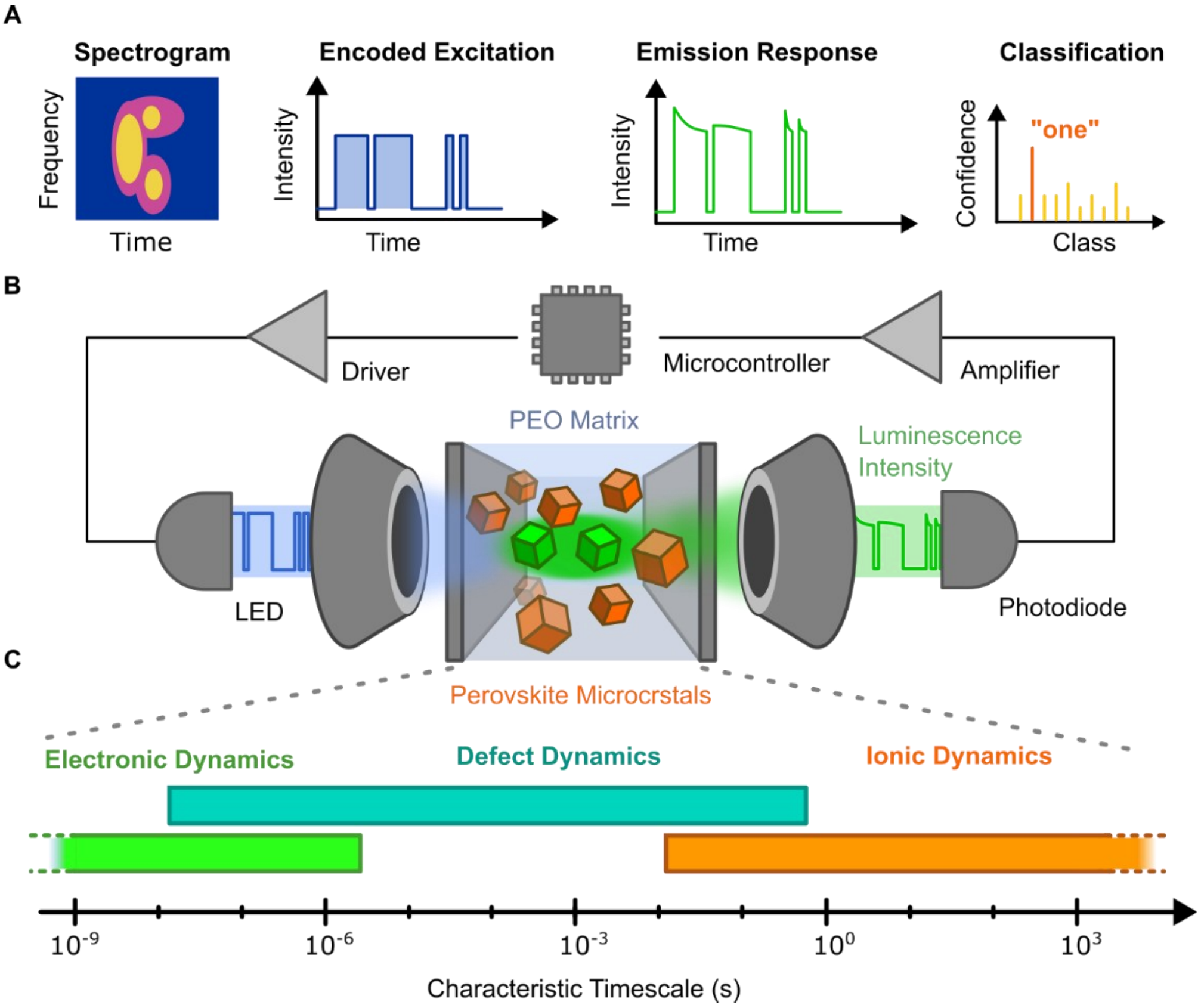

**Figure 1: All-optical opto-ionic reservoir computing on a microcontroller-based device.** **A** Operating principle. An input signal, e.g. a spoken word audiogram, is encoded as a train of optical excitation pulses. The photoluminescence emitted by the active material forms the reservoir response, and a trained linear readout maps it to an output class. **B** Device schematic. A microcontroller encodes the input and drives a 400 nm LED through a current driver, optically exciting a composite film of $MAPbBr_3$ perovskite microcrystals dispersed in a PEO matrix. The resulting luminescence is collected by a photodiode, amplified, and digitized. **C** Physical processes underlying the reservoir dynamics, shown with their approximate characteristic timescales: electronic dynamics (carrier recombination and trapping, nanoseconds to microseconds), defect dynamics (trapping, detrapping, and defect formation, microseconds to seconds), and ionic dynamics (halide migration and redistribution, seconds to hours).

## 2.2 History-dependent reservoir response across timescales

First, we probe the multi-scale memory of our device with a paired-pulse protocol, analogous to the paired-pulse facilitation and depression used to characterize short-term plasticity in biological synapses and neuromorphic devices.[38] (Fig. 2A) The material is excited by two pulses of equal length separated by a variable delay, and the paired-pulse ratio is defined as the mean PL during the second pulse divided by the mean PL during the first. A ratio above one corresponds to facilitation, in which recent excitation increases the response, and a ratio below one to depression, in which it decreases the response. As shown in Fig. 2B and Fig. 2C, the paired-pulse ratio in our device varies continuously with both delay time and pulse length and crosses between facilitation and depression as these parameters are changed. The sign and magnitude of the response thus encode the recent input history, and the crossover reflects the competition between the fast, carrier-mediated processes that raise the PL and the slower trap- and ion-mediated processes that suppress it.

To quantify this memory from a computational standpoint, we applied bursts of random bit sequences. Each burst begins with a reference pulse, used to normalize the read-out and remove slower dynamics, followed by a random bit sequence and a final read pulse (Fig. 2D). The PL during the read segment depends on the preceding sequence (Fig. 2E), so the instantaneous emission retains information about earlier inputs. We quantify this retention with the reservoir memory capacity, defined as the degree to which past bits can be reconstructed from the read segment.

Repeating the experiment for bit rates from 10 Hz to 1MHz shows that memory depth remains consistent across the entire range (Fig. 2F). A physical process contributes most strongly to the memory when its relaxation time is comparable to the bit period, so the memory capacity as a function of bit rate maps the distribution of active timescales in the material.

To visualize the nonlinear transformation performed by the reservoir, we extracted two features from each read segment at a bitrate of 100kHz (Fig. 2E). Feature 1 corresponds to the mean PL intensity in the first 10 microseconds of the read segment, while feature 2 corresponds to the mean intensity between 10 and 30 microseconds of the read segment, normalized by feature 1. Fig. 2G shows the resulting state space for all 1- to 5-bit input sequences. Distinct bit sequence input histories map to separable regions of this space, allowing a simple readout to distinguish them. The progressive branching of the trajectories with increasing sequence length shows that the device preserves information about successive bits rather than collapsing them onto a common state.

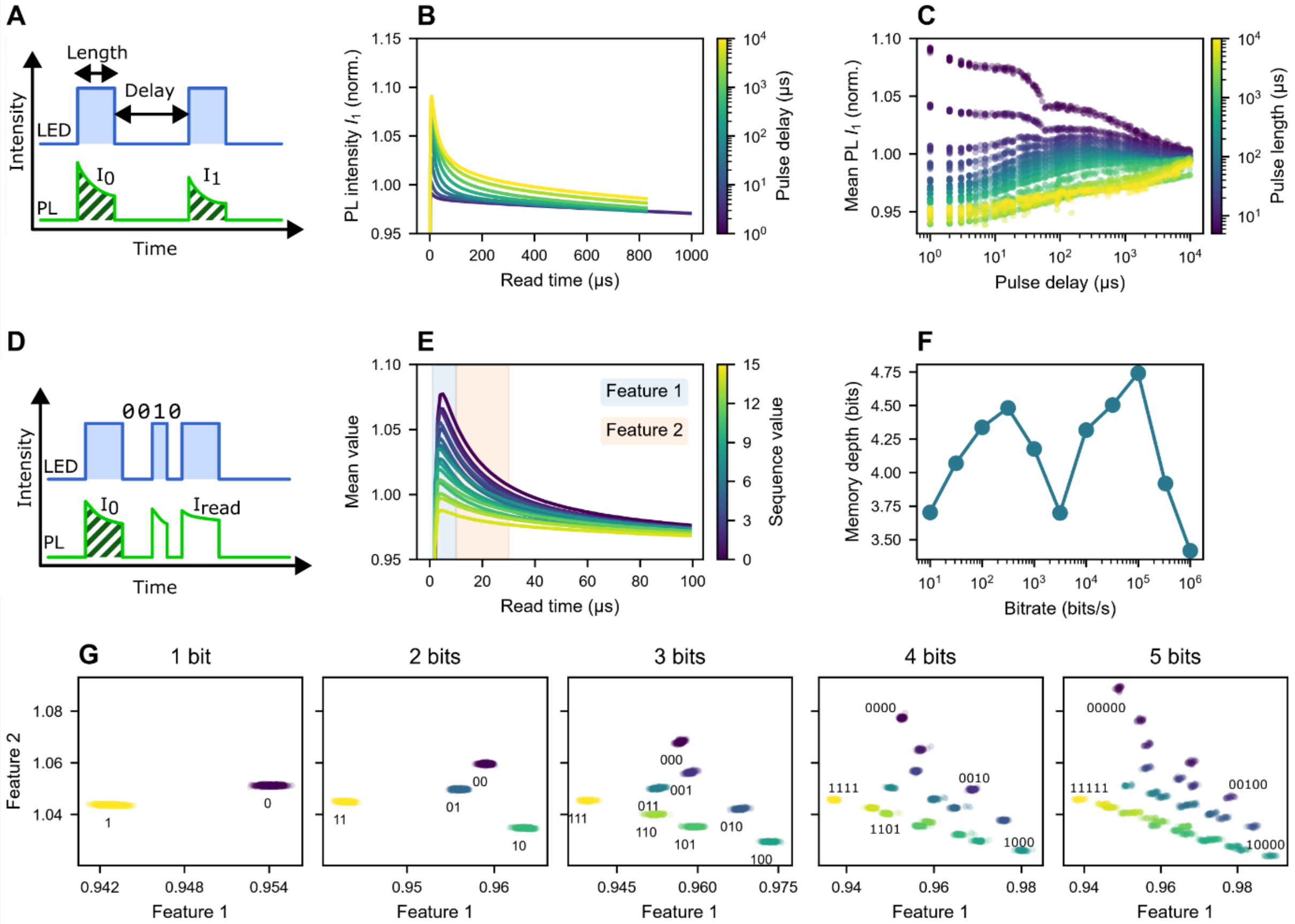

**Figure 2: History-dependent photoluminescence and multi-timescale memory.** **A** Paired-pulse protocol. The material is excited by two pulses of equal length separated by a variable delay, and the paired-pulse ratio is formed from the mean PL of the second pulse, $I_1$, normalized to that of the first, $I_0$ (hatched regions). **B** PL transient during the second pulse, $I_1$, as a function of time into the pulse, for different pulse delays. The response varies with the delay, lying above the reference at short delays and falling below it at long delays. **C** Mean paired-pulse ratio versus pulse delay and pulse length, showing that the sign and magnitude of the response depend on both timing parameters across four decades of delay. **D** Bit-sequence protocol. Each burst begins with a reference pulse ($I_0$), followed by a random bit sequence encoded in the LED signal and a final read pulse ($I_{read}$); the PL during the read segment depends on the preceding sequence. **E** Mean PL during the read segment for all 16 four-bit sequences, showing that different input histories produce distinguishable read transients. Shaded bands mark the two windows from which mean PL intensities labeled Feature 1 and Feature 2 are extracted by averaging. **F** Memory depth as a function of bit rate. **G** Reservoir state space, spanned by the two features of panel E.

## 2.3 Physics-motivated model of the multi-timescale opto-ionic response

The photoluminescence dynamics of the system can be described by a physics-motivated nonlinear fading memory model. We drove the system with optical excitation test signals encoded as random telegraph noise (RTN) and analyzed the resulting photoluminescence (Fig. 3A). The LED was switched randomly between its off and on states, with dwell times drawn independently from a log-uniform distribution spanning 5 microseconds to 1000s of seconds, limited by the design of the LED driver and acquisition electronics. This distribution delivers comparable excitation energy per decade of frequency and therefore probes the material uniformly across the timescales relevant to the device. During each on-segment the PL was sampled at the maximum rate achievable by the electronics (1MSa/s).

Each excitation triggers a relaxation that proceeds across many timescales, and its shape and amplitude depend on the recent illumination history rather than on the instantaneous input alone. A time-invariant system with fading memory of this kind can be approximated by a Volterra series, in which the output is expanded as integrals over the input history weighted by linear, quadratic, and higher-order kernels.[39] Identifying these kernels directly across many decades is impractical, so we used a more compact representation in which the input history is first projected onto a bank of linear filters and a static nonlinearity then maps the filter outputs to the output.[40] Because the physical system is a relaxation process, we chose the filters to be leaky integrators, i.e. exponentially weighted moving averages (EWMAs) of the LED signal, with relaxation times $\tau$ logarithmically spaced from $10^{-6}$ s to $10^{6}$ s (Fig. 3B), selected by the expected timescales of opto-ionic physical processes. While this constitutes a non-orthogonal basis, it makes the relation to physical processes explicit and the model more interpretable.

Using a time-ordered 90/10 train and test split, which prevents leakage of history across the boundary (Fig. 3C), we fitted three forward models of increasing expressivity to predict the instantaneous luminescence PL(t) from the filter outputs (Fig. 3D, E, F). These models characterize the material's transfer function: A linear ridge regression, equivalent to retaining only the first-order Volterra kernel, captures the gross trend but leaves systematic residuals at both small and large PL values. Adding quadratic interaction terms improves the fit significantly, indicating non-linear connections between history features. A gradient-boosted tree ensemble (XGBoost),[41] which can represent arbitrary high-order interactions among the filter outputs, reaches highest prediction accuracy. This excess in accuracy over the linear model is distributed across the entire band of probed timescales (Figure S3).

We draw two conclusions from this analysis. A model of the filter outputs alone reproduces the time-dependence of the PL, indicating that these history features are sufficient to determine the PL evolution. This confirms that the device behaves as a deterministic system with fading memory whose response is well described by a number of relaxation channels. Second, the large gap in prediction accuracy between the linear and the nonlinear models shows that the mapping from history (excitation) to signal (PL) is strongly nonlinear and cannot be captured by any low-order kernel, requiring product terms that combine filter outputs from different timescales.

SHAP analysis of the XGBoost model[42] (Fig. 3I) reveals a peak at $10^{-5}$ s, consistent with defect screening by photogenerated carriers. This is followed by a negative peak at $10^{-2}$ s, tentatively attributed to photogenerated defects. The two contributions cross over near $10^{-3}$ s, where they approximately cancel. This timescale aligns with the drop in bit-memory performance at $10^{3}$ microseconds (Fig. 2F). At longer timescales, a broad negative continuum emerges, which we attribute to the range of ionic processes[43]. While the full timescale of the experiment and model reaches 60h (~ $10^{5}$ s), the maximum dwell time is 1000 s. Reversible processes can therefore be identified only up to this threshold. Data at longer timescales can still be fitted to maintain model accuracy, but the resulting components mainly reflect slow drift, whose reversibility and therefore utility as reservoir dynamics cannot be determined. Compared with the XGBoost model, the linear model is too simple to capture the full dynamics. Its weights therefore provide only a broad indication of the relevant timescales. The quadratic model fits the data better, but its many coupling terms are difficult to interpret individually. Instead, the fitted coefficients can be viewed as a fingerprint of the sample’s dynamics. The off-diagonal terms are distributed evenly across timescales, consistent with broadband nonlinear reservoir behavior.

Taken together with the memory capacity results of the previous section, which show that past inputs can be recovered from the emission, these findings establish that the material's state carries information about the illumination history at every accessible timescale from 1 microsecond to 1000 seconds, spanning nine orders of magnitude.

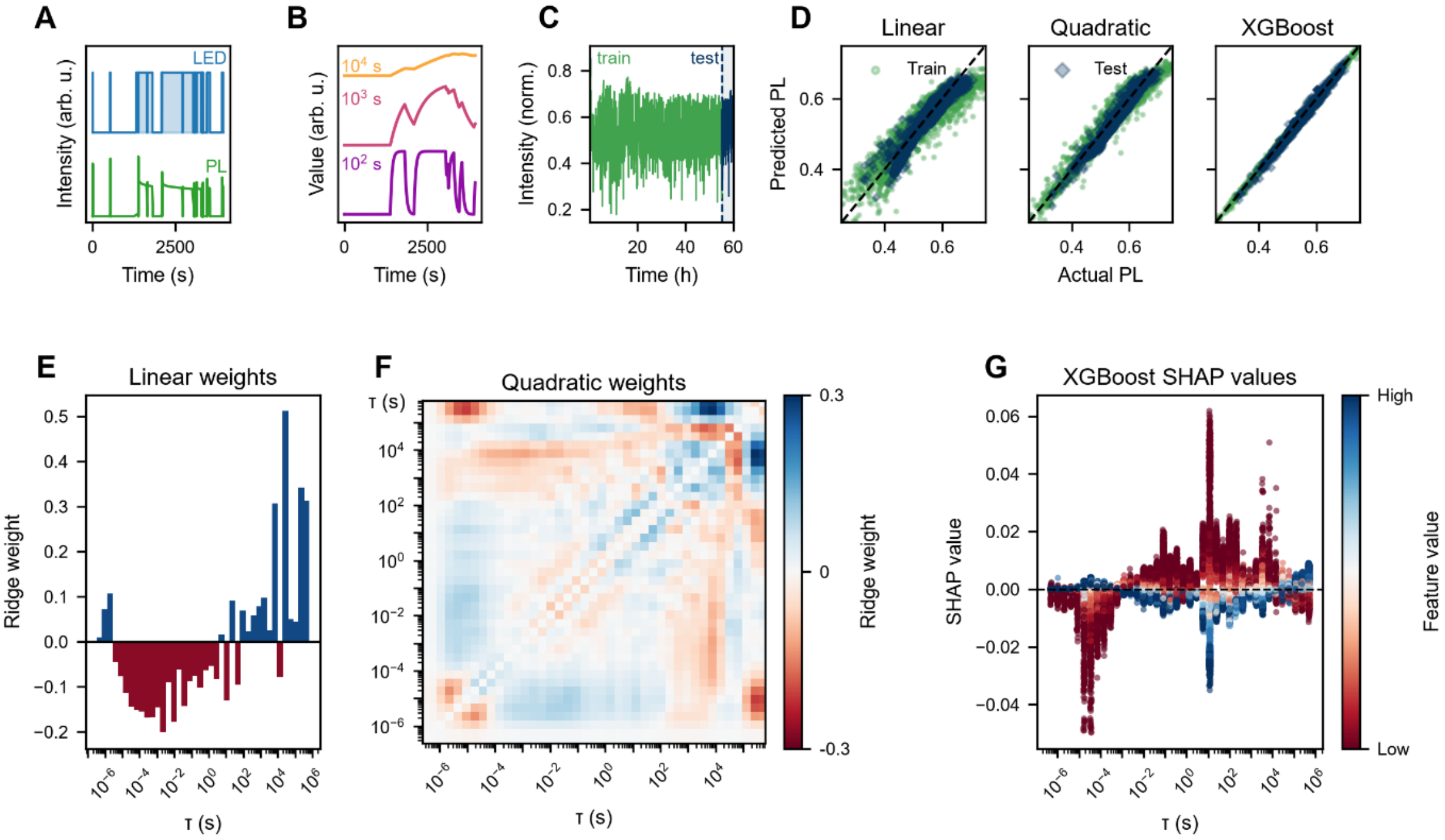

**Figure 3: System identification of the multi-timescale opto-ionic response**. **A** Representative segment of the random telegraph noise input and the measured photoluminescence. Every switching event triggers a relaxation whose shape depends on the recent illumination history. **B** History features: exponentially weighted moving averages (leaky integrators) of the LED signal for three representative relaxation times, illustrating how the filter bank encodes the illumination history across timescales. **C** Full 60 h dataset with the time-ordered 90/10 train and test split. **D E F** Measured versus predicted PL for the three forward models of increasing expressivity: linear ridge regression (D), ridge regression with quadratic interaction terms (E), and a gradient-boosted tree ensemble (XGBoost, F). XGBoost reconstructs the PL with the best accuracy, showing that the mapping from history to emission is strongly nonlinear. **G H I** Interpretation of the fitted model weights along the timescale axis $\tau$.

## 2.4 Reservoir operation and performance exploration with NARMA2 task

We demonstrate the capability of our system for reservoir computing across timescales using the NARMA2 benchmark. The objective of this task is to reproduce the output $y(t)$ of the NARMA2 system, which contains both history-dependent and nonlinear components. If a linear readout can predict $y(t)$ from the reservoir state, the reservoir must retain information about past inputs (memory) and provide nonlinear transformations of them (Fig. 4A, B). A random sequence $u(t)$ is written into the device using a delay-based encoding (Fig. 4C, D). In each iteration, the LED is first switched off for a variable delay whose length encodes the value $u(t)$ as u(t) x $t_{write}$. The LED is then switched on for a constant time $t_{read}$, during which the current reservoir state is read out. The PL at different time points within the read segment serves as the reservoir nodes. A linear model is trained to predict y(t) from the read-out reservoir state, and its performance is evaluated with 5-fold cross-validation. Prediction quality is quantified by the normalized mean square error (NMSE). Fig. 4B shows that the predicted sequence closely follows the true NARMA2 output. Fig. 4D shows the corresponding illumination and PL traces. By varying the lengths of the write and read segments ($t_{write}$ and $t_{read}$), we change the sample rate and thereby the frequency of the reservoir dynamics that are probed. Our system reaches a best-case NMSE of $4x10^{-2}$ at $t_{write} \approx 10^4$ µs, $t_{read} \approx 3x10^3$ µs (Fig. 4F), which is on par with other ion-based and optoelectronic reservoir computing approaches.[12,13,44] Because $t_{write}$ and $t_{read}$ can be tuned independently, a good operating point with sufficient NMSE can be found for any desired data rate between $10^2$ and $10^6$ microseconds, so our device can be adapted by data encoding and read-out to tasks with very different temporal scales. (Fig. 4E,F)

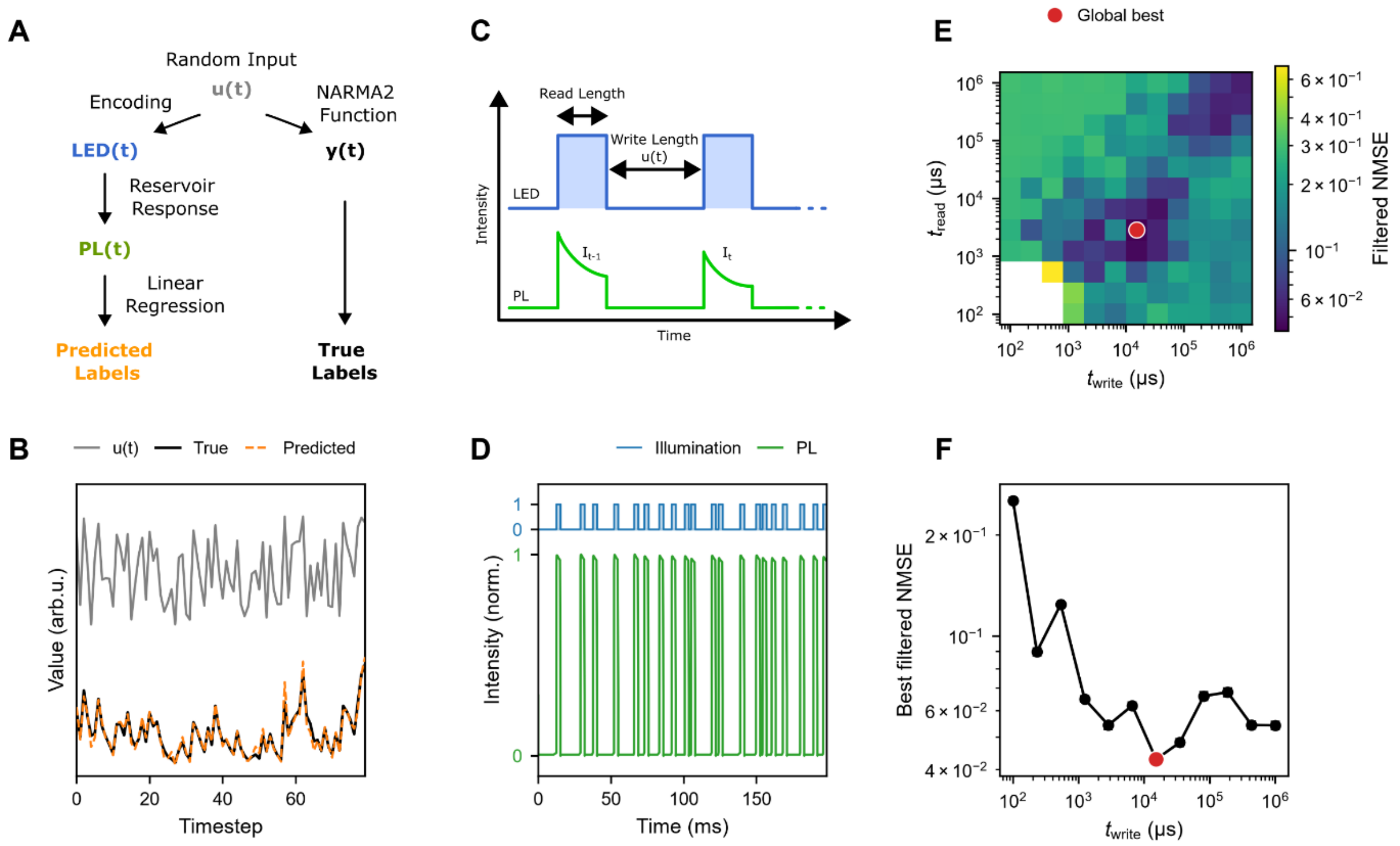

**Fig. 4: NARMA2 benchmark across timescales.** **A** Workflow: a random input u(t) is encoded onto the LED signal, the PL response is read out and mapped to the predicted NARMA2 output via linear regression, and compared with the true labels. **B** Input u(t), true NARMA2 output, and prediction at the global best. **C** Delay-based encoding: the LED-off delay (write length) encodes u(t), followed by a constant read segment (read length). **D** Corresponding illumination and PL traces. **E**, **F** Best filtered NMSE as a function of $t_{write}$ and $t_{read}$.

## 2.5 Real-time Audio Processing and Digital Reservoir Training

We demonstrate that our physical reservoir can process a realistic edge-computing workload by benchmarking it on the Free Spoken Digit Dataset (FSDD), using the surrogate model trained earlier to optimize how audio is encoded into the device. The overall processing rate is chosen so that the data is processed at the same rate that it is produced in the real world, i.e. one spoken digit per second. FSDD was chosen because spoken digits carry information on several timescales, from fast spectral changes within a phoneme to slower changes across the utterance. This matches the multi-timescale dynamics of the reservoir, and keyword-style recognition is a typical edge-computing use case in home appliances.

Each one second audio clip is converted into a spectrogram using a filter bank with 4-32 channels and 4-32 time-bins (Fig. 5A). At each time step, the channel values are written into the reservoir using pulse width modulation (PWM), in three phases (Fig. 5B). First, the LED is turned on for a constant duration to obtain a reference PL intensity, which removes slow background drifts. Second, the channel values are written sequentially, each encoded as the width of an illumination pulse. Third, a constant-length "on" segment reads out the reservoir state, with different delay points within this segment representing the individual reservoir nodes. A linear ridge classifier is then trained on these node readouts to predict the spoken digit. Accuracy is evaluated with 5-fold cross-validation and compared against a linear model trained directly on the spectrogram, which isolates the performance gained from the reservoir itself.

To optimize the encoding, we used the XGBoost model trained earlier as a digital twin, this time retraining it on shorter timescales and with a larger number of short-scale examples to increase its accuracy in the regime relevant for PWM. We chose an initial “best guess” set of encoding parameters (e.g., pulse widths, read segment length, number of time bins and channels). With this baseline encoding, the reservoir reached a cross-validated accuracy of about 0.47, performing worse than the linear baseline on the spectrogram (Fig. 5E).

Next, we ran an evolutionary optimizer (CMA-ES) on the device digital twin, using the cross-validated accuracy of the simulated reservoir as the fitness function (Fig. 5C). The search was staged from low to high fidelity at generation 100, with cheap low-fidelity evaluations used for broad exploration, followed by more accurate evaluations for refinement. We then applied the best device configuration found in simulation to the physical hardware. The optimized encoding reached a cross-validated accuracy of about 0.83, compared with about 0.58 for the linear spectrogram baseline, a margin of +0.25 (Fig. 5E). The confusion matrix (Fig. 5D) shows that the correct class is predicted for the large majority of samples in every digit class. This shows that the surrogate model, trained once on device data, can be used to design input encodings that transfer to the real hardware. The possibility to design and train our reservoir substrate using a digital twin, holds large potential for successful translation to a multitude of processing tasks.

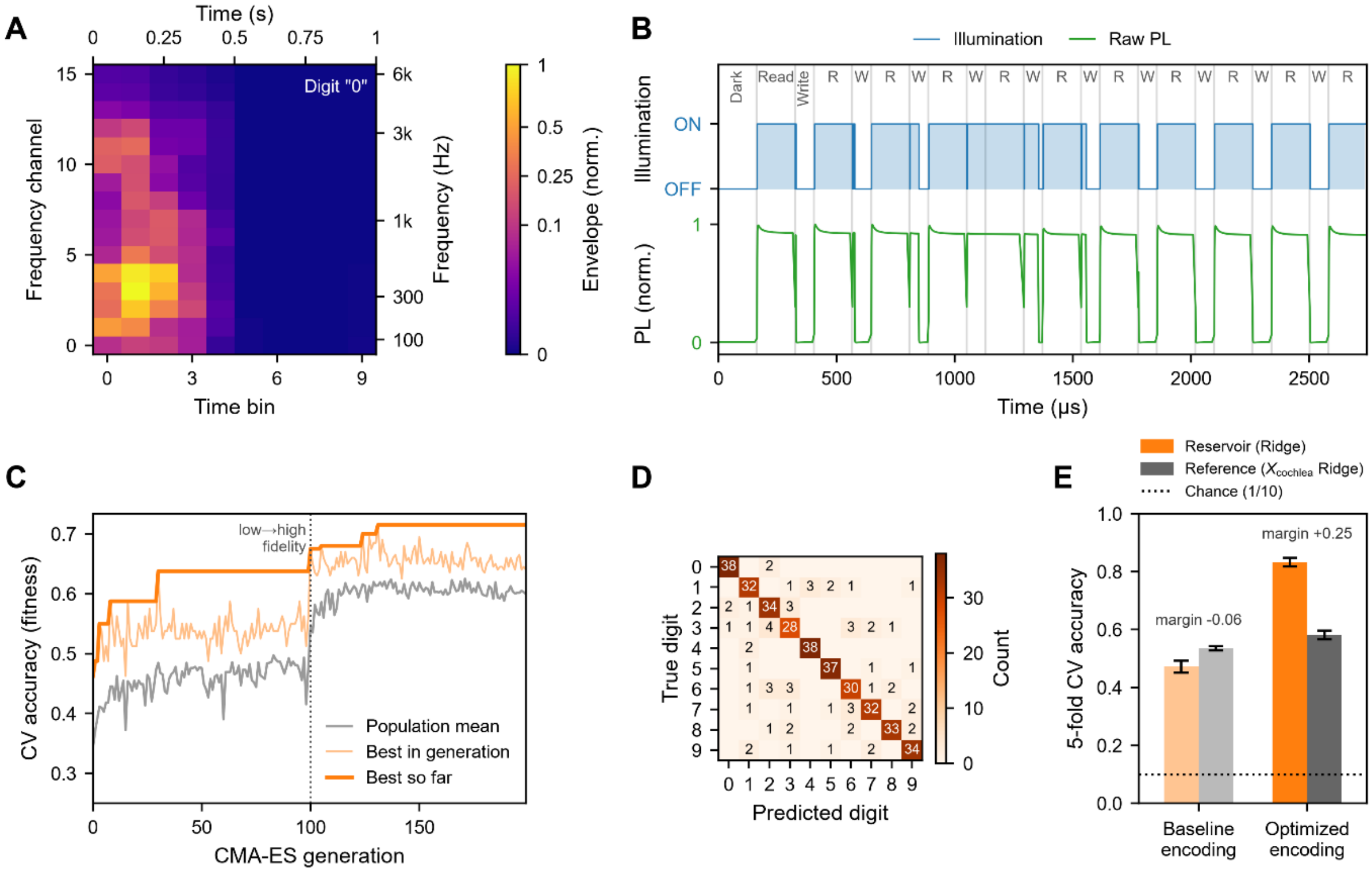

**Fig. 5: Real-time audio processing and model-based encoding optimization.** **A** Example spectrogram of a spoken digit. **B** PWM encoding scheme: dark, read, and write segments of the illumination and the resulting raw PL response. **C** CMA-ES optimization progress on the simulated device, showing population mean, best in generation, and best so far. The dotted line marks the switch from low to high fidelity. **D** Confusion matrix of the optimized reservoir on experimental data. **E** 5-fold CV accuracy for baseline and optimized encodings, for the reservoir and the spectrogram reference.

## 2.6 Excitation dynamics under modulated illumination

To resolve the photophysical mechanism by which LED illumination history alters the PL state, we performed time-resolved PL spectroscopy with a femtosecond pump laser for excitation and an ICCD camera for detection, while modulating the continuous-wave excitation with the RTN protocol used above (Figure 6A). A full delay scan takes 60 seconds, so the time resolution is coarser than in the intensity measurements. We therefore limited the RTN dwell times to 1 h and acquired continuously for 72 h.

The kinetics remain stable throughout the run, as shown by the small standard deviation of the average decay (Fig. 6B). A global nonlinear biexponential fit with constant offset yields $\tau_1$ = 1.72 ns and $\tau_2$ = 10.7 ns. Because the decay shape does not change appreciably, the individual traces can be treated as perturbations around this solution: We linearized the model about this global fit and obtained the parameters of each time step by linear least squares using the analytic derivatives with respect to each parameter.

The parameter traces (Fig. 6D) against time show that $\tau_2$ follows the illumination, switching between 9.5 and 11.9 ns together with CW illumination. Applying the filter bank and XGBoost model of the previous section to each parameter confirms this (Fig. 6E). For $\tau_2$, 89% of the variance originates from filters with $\tau \leq 1$ h, the range accessible to the dwell-time modulation, whereas $\tau_1$ contains only 33% short-term variance and is otherwise drift and noise.

Two observations show that this modulation is not simply the instantaneous effect of the additional carriers injected by the LED: First, the offset C is small compared to the overall decay amplitude and changes little over the run, indicating that the steady-state carrier density from the CW illumination is small relative to the density generated by each femtosecond pulse. Second, $\tau_2$ continues to evolve well after the LED transitions rather than settling immediately, so its change cannot be attributed to a direct shift in the recombination rate under added excitation.

Instead, the behavior points to a defect-mediated process. A change in the non-radiative defect population alters the trap-mediated capture rate and therefore acts on the slower decay component, while the fast initial rate is set by the mutual interaction of the photogenerated excitations at the high densities reached directly after the pump pulse and is largely insensitive to it. That the illumination modulates $\tau_2$, but not $\tau_1$, thus indicates that the optical input manipulates the defect configuration rather than the intrinsic kinetics. A quadratic interaction map for $\tau_2$ (Fig. 6F) shows off-diagonal structure between 10 s and 2000 s, so the multiplicative coupling across timescales found for the PL intensity is already present in the excited-state kinetics.

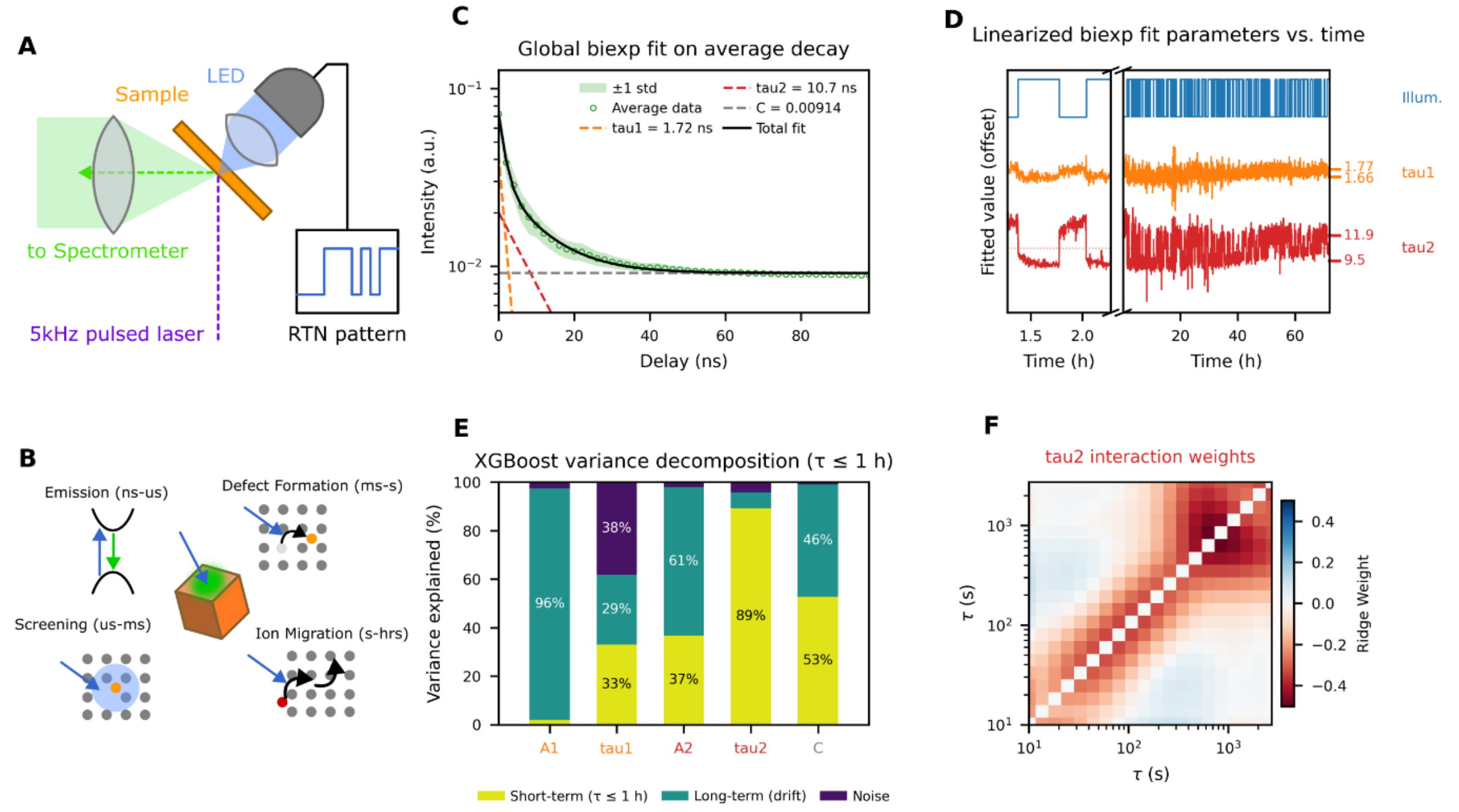

**Figure 6: Time-resolved photoluminescence under modulated illumination.** **A** Experimental setup. The sample is excited by a 5 kHz pulsed laser, while a blue LED, driven by a random telegraph noise (RTN) pattern, provides modulated background illumination. The PL is directed to a spectrometer. **B** Schematic of the physical processes spanning the relevant timescales: emission (ns–µs), screening (µs–ms), defect formation (ms–s), and ion migration (s–hrs). **C** Average PL decay over the full 72 h run with ±1 standard deviation (shaded) and a global biexponential fit with constant offset (black), with the individual components shown as dashed lines ($\tau_1 = 1.72$ ns, $\tau_2 = 10.7$ ns, $C = 0.00914$). **D** Fit parameters per time step from linearized least squares about the global fit, with the RTN-modulated illumination shown on top (blue). $\tau_2$ follows the CW modulation, whereas $\tau_1$ does not. The axis break separates an expanded view of the first ~2 h from the full 72 h trace. **E** Variance of each fit parameter ($A_1$, $\tau_1$, $A_2$, $\tau_2$, $C$) explained by the XGBoost model on the leaky-integrator filter bank, split into short-term contributions ($\tau \leq 1$ h), long-term drift, and noise. $\tau_2$ shows the largest share of variance (89%) explained by short-term, high-frequency components associated with the LED modulation. **F** Quadratic ridge interaction weights for $\tau_2$, showing multiplicative coupling of filter outputs at distinct timescales, as in Fig. 3F.

## 3 Conclusions

We report that light-driven ion and defect dynamics in a halide perovskite act as an all-optical physical reservoir with memory that spans nine orders of magnitude in time. We show that carrier trapping, defect formation and ion migration form a coupled dynamic system that can be used for real-time computation. Because such processes affect the same photoluminescence signal, our substrate covers an exceptionally wide range of timescales that other reservoir systems only reach by combining several devices or delay elements. This makes the platform highly suited to tasks where relevant information arrives on very different timescales, or where resource-efficient solutions are desired, e.g. in smart sensors on the edge of a network.

Separating the dynamics into a bank of linear filters followed by a static nonlinearity shows that the PL is a deterministic fading-memory system, with the nonlinearity originating partially from products between different timescales. The model has a powerful practical use: Optimizing the input encoding using the surrogate model, our hardware can be adapted to new tasks without costly experimental optimization.

While the shortest timescale included in the model was in the range of microseconds, this is mainly a limitation of the driving electronics: Hybrid perovskites have excited state dynamics down to the nanosecond scale, which extend the range of accessible reservoir timescales, albeit at a higher hardware cost. Because the platform runs on inexpensive microcontroller-based hardware, combining the presented solution directly with optical sensors is a promising route for processing multi-timescale information at the edge.

# 4 Methods

## 4.1 Perovskite Film Preparation, based on Alahbakhshi et al.[45]

Glass substrates (#1, 20 mm) were ozone-treated for 30 min. All subsequent preparation and processing were carried out in a glovebox. The perovskite precursor solution was prepared by dissolving methylammonium bromide (MABr) and lead bromide ($PbBr_2$) in N,N-dimethylformamide (DMF) at a 1.5:1 molar ratio and a total precursor concentration of 500 g $L^{-1}$. Polyethylene oxide (PEO) was separately dissolved in DMF at 16 g $L^{-1}$. The PEO solution and perovskite precursor solution were mixed at a 4:1 ratio, and 50 μL of the mixture was spin-coated onto each substrate at 4000 rpm for 1 min. The films were then annealed at 60 °C for 3 min.

For encapsulation, 100 μL of a 100 g $L^{-1}$ poly(methyl methacrylate) (PMMA) solution in chlorobenzene was spin-coated onto the film at 4000 rpm for 1 min. The films were then annealed at 60 °C for 3 min. After spin-coating, the coated substrates were cut into 5 × 5 mm pieces and taken out of the glovebox before measurement.

## 4.2 Instrument and acquisition.

A custom PCB provides optical writing and readout of the perovskite composite through a single optical channel, without electrical contacts to the sample. An RP2040 microcontroller controls a 400 nm LED (25 mW), which is driven at a fixed current set by a 12-bit DAC (set to full scale for all measurements) and switched fully on and off by a digital gate. The stimulus is therefore always binary, and information is carried only in its timing. Excitation light is filtered (315-445 nm), reflected by a 490 nm longpass dichroic mirror and focused onto the sample. The PL is collected through the same lens, transmitted through the dichroic mirror and a 495 nm longpass filter, and focused onto a silicon photodiode. The photocurrent is converted to a voltage by a transimpedance amplifier ($10^5$ V/A), further amplified by a programmable-gain stage (set to x5 for all measurements) and digitized by a 16-bit ADC at 1 MSa/s.

The instantaneous LED state is recorded alongside every PL sample. Each data point carries the index of its last raw ADC sample, which preserves absolute timing even when points are binned. Optionally, data are log-binned: after every illumination switch, consecutive raw samples are averaged in bins whose width grows geometrically (factor 1.2 per bin, starting from one sample), restarting at each switch. This retains 1 µs resolution immediately after a switch while averaging down noise over long dwell times.

Random stimuli (dwell times, pulse delays, bit words and NARMA inputs) are generated on the instrument in real time from a seeded pseudo-random generator; the host regenerates the identical sequence from the seed wherever labels are required. Data-driven stimuli (speech) are computed on the host and streamed to the instrument during acquisition.

## 4.3 Paired-pulse facilitation measurements

The sample was excited with pairs of equal pulses with length $t_{pulse}$, scanned from 5 µs to 10 ms in 15 log-spaced steps, with the inter-pulse delay $\Delta t$ drawn per burst from a random log-uniform distribution between 1 µs and 10 ms. Each $t_{pulse}$ was measured for 30 s at 1 µs sampling rate with logarithmic binning.

The PL was normalized to [0, 1] over the whole run, and the first two samples after each pulse onset were dropped to exclude the instrument response. The facilitation ratio was calculated per burst as the integrated PL of the second pulse divided by that of the first, and evaluated as a function of $\Delta t$ and $t_{pulse}$.

## 4.4 Bit-sequence memory measurements

Random bit sequences with word length between 1-5 bits were applied and the PL during a final read window was analyzed. Bit durations were scanned from 1 µs to 100 ms (11 log-spaced values). The read window was scaled with the bit duration (5× bit length) so that the readout covers the same relative timescale. Log-binning was applied. Each read window was normalized to its own bright reference ($read_1$) and dark baseline (erase) to remove slow brightness drift between bursts. Two features were extracted from each read window: F1, the mean from 1 to 9 µs, and F2, the mean from 10 to 29 µs divided by F1, capturing early amplitude and decay shape, respectively. Memory depth was defined as $\sum_k max(0, 2 * acc_k - 1)$ , where $acc_k$ is the 5-fold cross-validation accuracy of a 3-nearest-neighbour classifier predicting bit k from the full normalized read window.

## 4.5 Photoluminescence response modeling from random telegraph illumination

The sample was driven with random telegraph noise (RTN) illumination in one run of 60 h on a fresh sample. On and off dwell times were drawn from a log-uniform distribution between 5 µs and 1000 s at full LED drive. The PL was sampled at 1 µs with logarithmic binning (R = 1.2). The illumination history was encoded as 40 leaky-integrator features (exponentially weighted moving averages of the LED signal) with relaxation times τ log-spaced from 5e-7s to 5e5s. Only illuminated time points at least 2 µs after a switching event were used, to exclude instrument-response artifacts. The data were split chronologically, with the first 90 % used for training and the last 10 % for testing.

Three models were fitted to predict the PL from the same features: A a linear ridge regression on differences of adjacent-τ features, B a quadratic ridge regression using the same features and all pairwise products; and C a gradient-boosted tree ensemble (XGBoost) with 500 trees, a depth of 5 and a learning rate of 0.05, trained directly on the EWMAs. Model performance was evaluated by comparing predicted and measured PL on the training and test sets.

## 4.6 NARMA-2 benchmark measurements

A random input sequence u(t) was written into the device by a variable-OFF encoding. The write duration $t_w$ and read duration $t_r$ were scanned on a grid, each from 100 µs to 1 s in 12 log-spaced steps, with the run length adapted per combination. The NARMA-2 target was computed from the u(t), with a 50-step washout. The PL samples within the fixed-length read window of each time step served as the feature vector. A ridge regression readout was trained and evaluated with 5-fold shuffled cross-validation. Performance was quantified by the NMSE (mean squared error divided by the target variance), after excluding the worst 1 % of squared errors.

## 4.7 Spoken-digit classification measurements

Audio clips from the Free Spoken Digit Dataset (FSDD) were converted into a cochleagram with 16 ERB-spaced band-pass channels (80 Hz to 6 kHz). Each channel was rectified, its envelope was extracted with the Hilbert transform, and the envelope was averaged into 10 time bins. Each recording was normalized to its own maximum. Each channel was written into the device as one burst, with the duty cycle of the pulse-width modulation (PWM) encoding the value in each time bin, and with read windows between the bins. The encoding parameters (number of channels, number of time bins, write grouping, burst orientation, $T_r$ and $T_w$) were optimized with CMA-ES against the fitted boosted-tree surrogate model of the material. For the first half of the generations, a low-fidelity objective was used (few recordings, 2-fold cross-validation) to move quickly toward good regions. For the second half, a high-fidelity objective (more recordings, 4-fold cross-validation) ranked the candidates more precisely. Two runs were measured on the same 400 FSDD recordings (40 per digit), presented in random class order. The first run used the baseline encoding (8 channels, 8 time bins, write grouping $g = 4$, bursts along time, $T_r = 50$ µs, $T_w = 20$ µs). The second used the optimized encoding (16 channels, 10 time bins, $g = 1$, one burst per channel, $T_r = 162$ µs, $T_w = 79$ µs). A ridge classifier with balanced class weights was evaluated with stratified 5-fold cross-validation, averaged over 10 shuffles to reduce the variance from the fold split. As a reference, the same classifier was trained on the flattened cochleagram, which isolates the margin gained from the reservoir beyond the input itself.

## 5 Acknowledgements

P.K. and F.D. acknowledge funding by the German Research Foundation (DFG) via Research Training Group GRK 2948/1 (project number 508754442). This work was funded by the Deutsche Forschungsgemeinschaft (DFG, project number 701882). The authors acknowledge the use of Claude Sonnet and Opus 5.5 (accessed via Mammouth; last accessed November 2026) to assist with programming, to support literature searches, and to assist with text drafting and refinement. All AI-generated content and suggestions were reviewed, revised, and approved by the authors, who take full responsibility for the accuracy and integrity of the work.

## 6 References

[1] A. Mehonic, D. Ielmini, K. Roy, O. Mutlu, S. Kvatinsky, T. Serrano-Gotarredona, B. Linares-Barranco, S. Spiga, S. Savel’ev, A. G. Balanov, N. Chawla, G. Desoli, G. Malavena, C. Monzio Compagnoni, Z. Wang, J. J. Yang, S. G. Sarwat, A. Sebastian, T. Mikolajick, S. Slesazeck, B. Noheda, B. Dieny, T.-H. (Alex) Hou, A. Varri, F. Brückerhoff-Plückelmann, W. Pernice, X. Zhang, S. Pazos, M. Lanza, S. Wiefels, R. Dittmann, W. H. Ng, M. Buckwell, H. R. J. Cox, D. J. Mannion, A. J. Kenyon, Y. Lu, Y. Yang, D. Querlioz, L. Hutin, E. Vianello, S. S. Chowdhury, P. Mannocci, Y. Cai, Z. Sun, G. Pedretti, J. P. Strachan, D. Strukov, M. Le Gallo, S. Ambrogio, I. Valov, R. Waser, *APL Materials* **2024**, *12*, 109201.

[2] Y. H. Jang, J.-K. Han, C. S. Hwang, *InfoScience* **2024**, *1*, e12013.

[3] D. R. Muir, S. Sheik, *Nat Commun* **2025**, *16*, 3586.

[4] S. Stepney, *Natural Computing* **2024**, *23*, 665.

[5] H. Jaeger, H. Haas, *Science* **2004**, *304*, 78.

[6] G. Tanaka, T. Matsumori, H. Yoshida, K. Aihara, *Physical Review Research* **2022**, *4*, L032014.

[7] L. Appeltant, M. C. Soriano, G. Van der Sande, J. Danckaert, S. Massar, J. Dambre, B. Schrauwen, C. R. Mirasso, I. Fischer, *Nat Commun* **2011**, *2*, 468.

[8] H. Wang, J. Hu, Y. Baek, K. Tsuchiyama, M. Joly, Q. Liu, S. Gigan, *Light: Science & Applications* **2025**, *14*, 245.

[9] D. Wang, Y. Nie, G. Hu, H. K. Tsang, C. Huang, *Nature Communications* **2024**, *15*, 10841.

[10] W. Huang, Y. Wang, J. Ming, S. Liu, J. Liu, J. Fu, H. Wang, W. Li, Y. Xie, L. Xie, H. Ling, W. Huang, *InfoMat* **2025**, *7*, e12658.

[11] C. Lian, C. Vagionas, T. Alexoudi, N. Pleros, N. Youngblood, C. Ríos, *Nanophotonics* **2022**, *11*, 3823.

[12] D. Nishioka, T. Tsuchiya, W. Namiki, M. Takayanagi, M. Imura, Y. Koide, T. Higuchi, K. Terabe, *Science Advances* **2022**, *8*, eade1156.

[13] K. Shibata, D. Nishioka, W. Namiki, T. Tsuchiya, T. Higuchi, K. Terabe, *Scientific Reports* **2023**, *13*, 21060.

[14] S. D. Stranks, H. J. Snaith, *Nature Nanotech* **2015**, *10*, 391.

[15] C. Eames, J. M. Frost, P. R. F. Barnes, B. C. O’Regan, A. Walsh, M. S. Islam, *Nat Commun* **2015**, *6*, 7497.

[16] J. Zhang, C. Li, M. Chen, K. Huang, *Journal of Physics D: Applied Physics* **2020**, *54*, 044002.

[17] A. Senocrate, E. Kotomin, J. Maier, *Helvetica Chimica Acta* **2020**, *103*, e2000073.

[18] A. Marunchenko, J. Kumar, A. Kiligaridis, S. M. Rao, D. Tatarinov, I. Matchenya, E. Sapozhnikova, R. Ji, O. Telschow, J. Brunner, A. Yulin, A. Pushkarev, Y. Vaynzof, I. G. Scheblykin, *J Phys Chem Lett* **2024**, *15*, 6256.

[19] Y. Zhao, M. Li, M. C. Wong, X. Han, F. Guo, Y. Liu, X. Lao, Z. Dang, S.-Y. Pang, Z. Wu, S. Ye, J. Hao, *Nature Communications* **2025**, *16*, 7516.

[20] A. Marunchenko, J. Kumar, A. Kiligaridis, D. Tatarinov, A. Pushkarev, Y. Vaynzof, I. G. Scheblykin, *ACS Energy Lett.* **2024**, *9*, 2075.

[21] J. Kumar, D. Lizotte, A. Marunchenko, D. Tatarinov, S. Singh, Y. Vaynzof, I. G. Scheblykin, *ACS Energy Lett.* **2025**, *10*, 3729.

[22] A. Marunchenko, J. Kumar, D. Tatarinov, A. P. Pushkarev, Y. Vaynzof, I. G. Scheblykin, *ACS Energy Lett.* **2024**, *9*, 5898.

[23] P. Kollenz, C. Herrle, L. Göhringer, N. Solhtalab, T. Wickenhäuser, W. Pernice, R. Klingeler, F. Deschler, *Advanced Materials* **2026**, *38*, e12575.

[24] D. Nishioka, H. Kitano, W. Namiki, S. Souma, K. Terabe, T. Tsuchiya, *ACS Nano* **2025**, *19*, 36896.

[25] S. D. Stranks, R. L. Z. Hoye, D. Di, R. H. Friend, F. Deschler, *Advanced Materials* **2019**, *31*, 1803336.

[26] L. M. Herz, *Annual Review of Physical Chemistry* **2016**, *67*, 65.

[27] W. Li, Z. Wang, F. Deschler, S. Gao, R. H. Friend, A. K. Cheetham, *Nat Rev Mater* **2017**, *2*, 16099.

[28] T. C. Sum, N. Mathews, *Energy & Environmental Science* **2014**, *7*, 2518.

[29] Y. Cho, H. R. Jung, W. Jo, *J. Phys. Energy* **2021**, *3*, 044005.

[30] S. G. Motti, D. Meggiolaro, A. J. Barker, E. Mosconi, C. A. R. Perini, J. M. Ball, M. Gandini, M. Kim, F. De Angelis, A. Petrozza, *Nature Photonics* **2019**, *13*, 532.

[31] K. Papadopoulos, O. K. Forslund, S. Cottrell, K. Yokoyama, P. K. Nayak, F. M. A. Noa, L. Öhrström, E. Nocerino, L. Börjesson, J. Sugiyama, M. Månsson, Y. Sassa, *Advanced Physics Research* **2024**, *3*, 2300120.

[32] Y. Luo, P. Khoram, S. Brittman, Z. Zhu, B. Lai, S. P. Ong, E. C. Garnett, D. P. Fenning, *Advanced Materials* **2017**, *29*, 1703451.

[33] T. Xu, Y. Meng, M. Wang, M. Li, M. Ahmadi, Z. Xiong, S. Yan, P. Chen, B. Hu, *Journal of Materials Chemistry C* **2019**, *7*, 8287.

[34] M. Cheng, B. Robinson, M. Shah, E. O. Badradeen, A. H. Mondragon, R. G. Rodriguez, J. Cui, Y. Lin, A. B. Kaul, F. Watanabe, G. Wangila, M. Mortazavi, C. Yan, Z. Guo, Q. Jiang, *Advanced Composites and Hybrid Materials* **2025**, *8*, 213.

[35] A. Oranskaia, J. Yin, O. M. Bakr, J.-L. Brédas, O. F. Mohammed, *The Journal of Physical Chemistry Letters* **2018**, *9*, 5474.

[36] Z. Ni, L. Zhao, Z. Shi, A. Singh, J. Wiktor, M. O. Liedke, A. Wagner, Y. Dong, M. C. Beard, D. J. Keeble, J. Huang, *Advanced Materials* **2024**, *36*, 2406193.

[37] J. Wang, X. Duan, W.-J. Yin, *The Journal of Physical Chemistry Letters* **2021**, *12*, 9328.

[38] R. S. Zucker, W. G. Regehr, *Annual Review of Physiology* **2002**, *64*, 355.

[39] S. Boyd, L. O. Chua, *Fading Memory and the Problems of Approximating Nonlinear Operators with Volterra Series*, EECS Department, University Of California, Berkeley, **1984**.

[40] V. Z. Marmarelis, *Annals of Biomedical Engineering* **1993**, *21*, 573.

[41] Tianqi Chen, Carlos Guestrin, **2016**, DOI 10.1145/2939672.2939785.

[42] Scott M. Lundberg, Su-In Lee, **2017**.

[43] N. Yantara, N. Mathews, *Joule* **2024**, *8*, 1239.

[44] S. Kan, K. Nakajima, T. Asai, M. Akai-Kasaya, *Advanced Science* **2022**, *9*, 2104076.

[45] M. Alahbakhshi, A. Mishra, R. Haroldson, A. Ishteev, J. Moon, Q. Gu, J. D. Slinker, A. A. Zakhidov, *ACS Energy Lett.* **2019**, *4*, 2922.

**Supporting Information**

# All-Optical Physical Reservoir Computing Across Nine Decades of Time Enabled by Hybrid Perovskite Opto-Ionics

**Philipp Kollenz, Lissy Phung, Moritz Lang, Felix Deschler***

Philipp Kollenz, Lissy Phung, Moritz Lang, Felix Deschler
Physikalisch-Chemisches Institut, Universität Heidelberg; Heidelberg, Germany
E-mail: deschler@uni-heidelberg.de

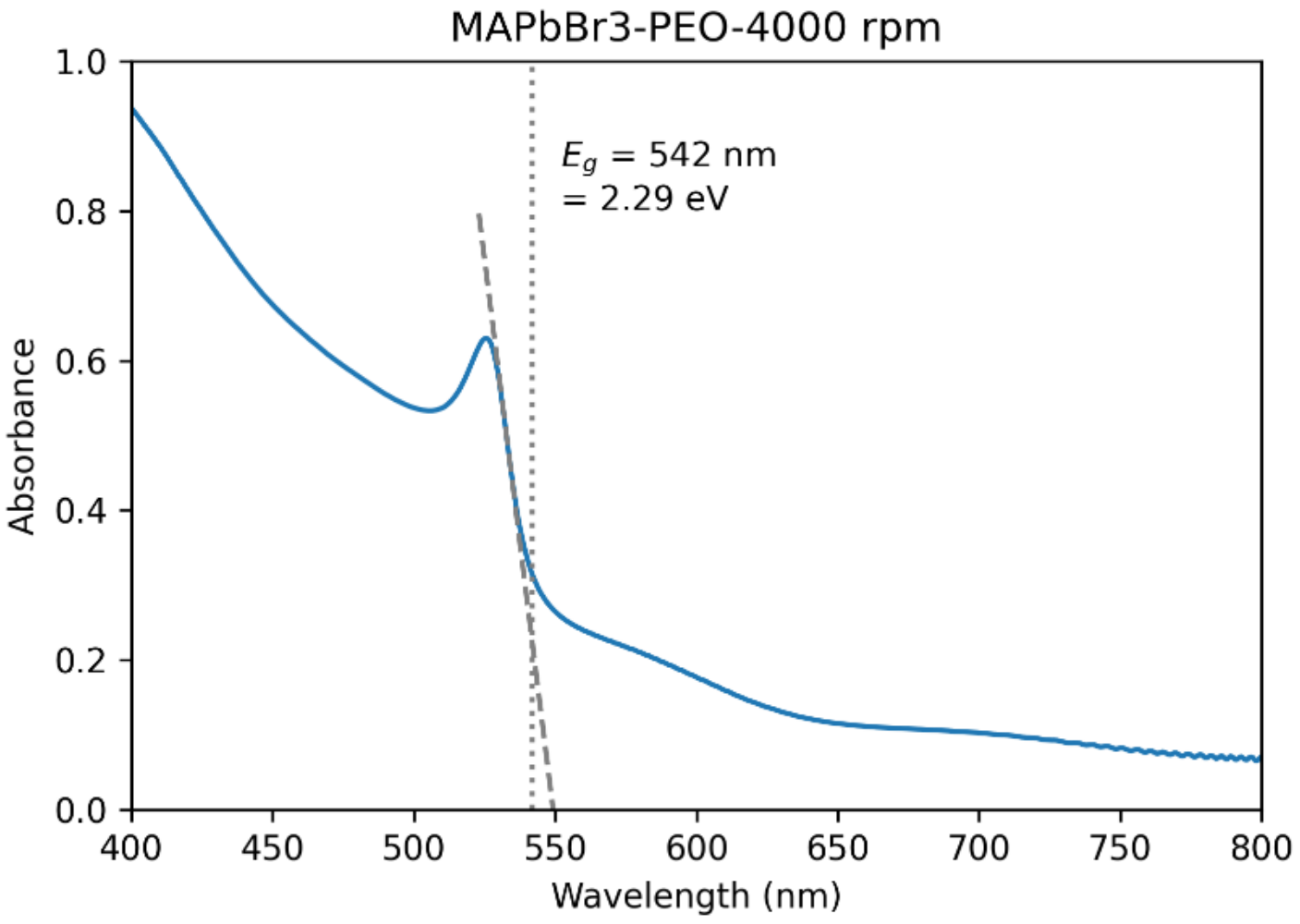

**Figure S1**: UV-vis absorption spectrum of the $MAPbBr_3$-PEO composite film.

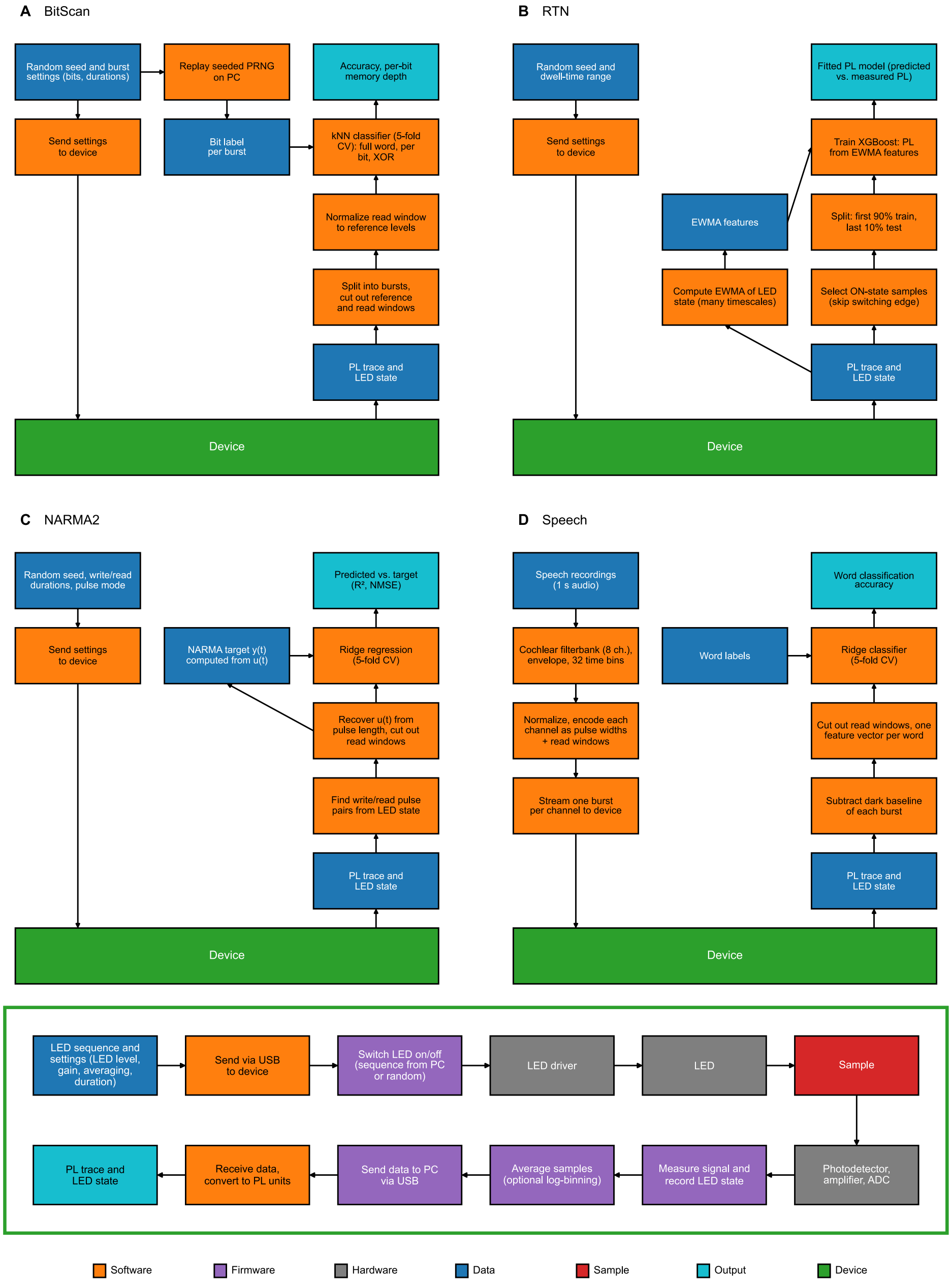

**Figure S2: Data flow for the benchmark tasks**. Processing pipelines for **A** Bit Memory, **B** Random Telegraph, **C** NARMA2 and **D** Spoken Digit classification. Each pipeline runs from the input data and settings, through the device, to the recorded PL trace, and then to the task-specific result. Bottom, Internal data flow of the device, from the LED sequence and settings sent by the PC, through LED switching, the sample and photodetection, to the PL trace returned to the PC.

## Timescale-resolved explained variance

To quantify which timescales of the illumination history contribute to the PL response, and how much of this contribution is nonlinear, we refitted the linear and XGBoost models of Figure 3 using restricted feature sets. The data, feature construction and model hyperparameters were identical: 40 leaky-integrator features with $\tau$ log-spaced between 0.5 µs and 500 ks, on-state samples at least 2 µs after a switching event, ridge regression on adjacent-$\tau$ feature differences, and XGBoost with 500 trees, depth 5 and learning rate 0.05. For each decade $k = -7 \ldots 5$, both models were refitted and the coefficient of determination $R^2$ was computed over all samples. The excess explained variance is the difference $R^2$ XGBoost - $R^2$ linear obtained with the same feature set.

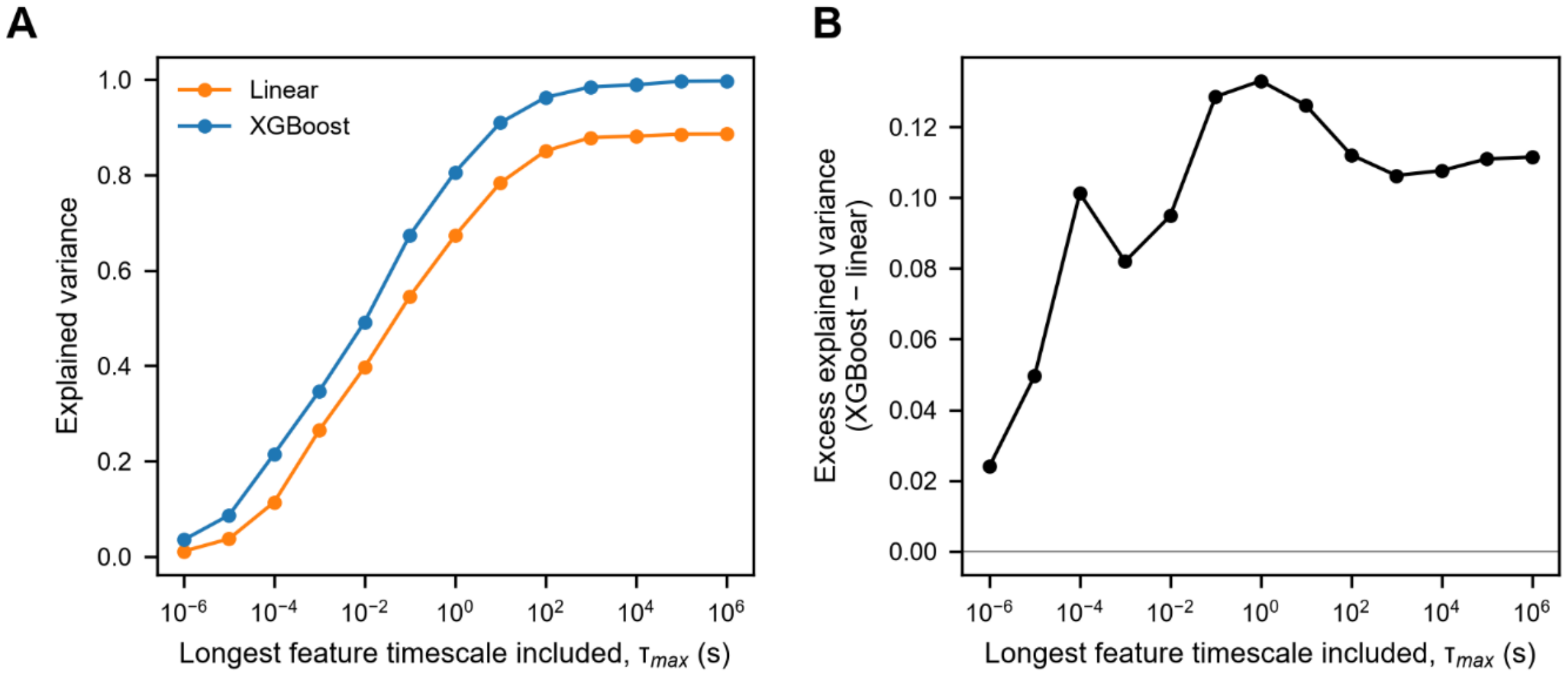

**Figure S3. Contribution of different timescales to the explained variance of the linear and gradient-boosted PL models**. **A** Fraction of PL variance explained by the linear (ridge) and XGBoost models when only illumination-history features with $\tau \leq \tau_{max}$ are provided; $\tau_{max}$ is increased in steps of one decade, so the rightmost point uses all 40 features (as in Fig. 3). **B** Excess explained variance of XGBoost over the linear model ($R^2$ XGBoost - $R^2$ linear) at each $\tau$_max. Explained variance is evaluated over all on-state samples of the 60 h RTN experiment.

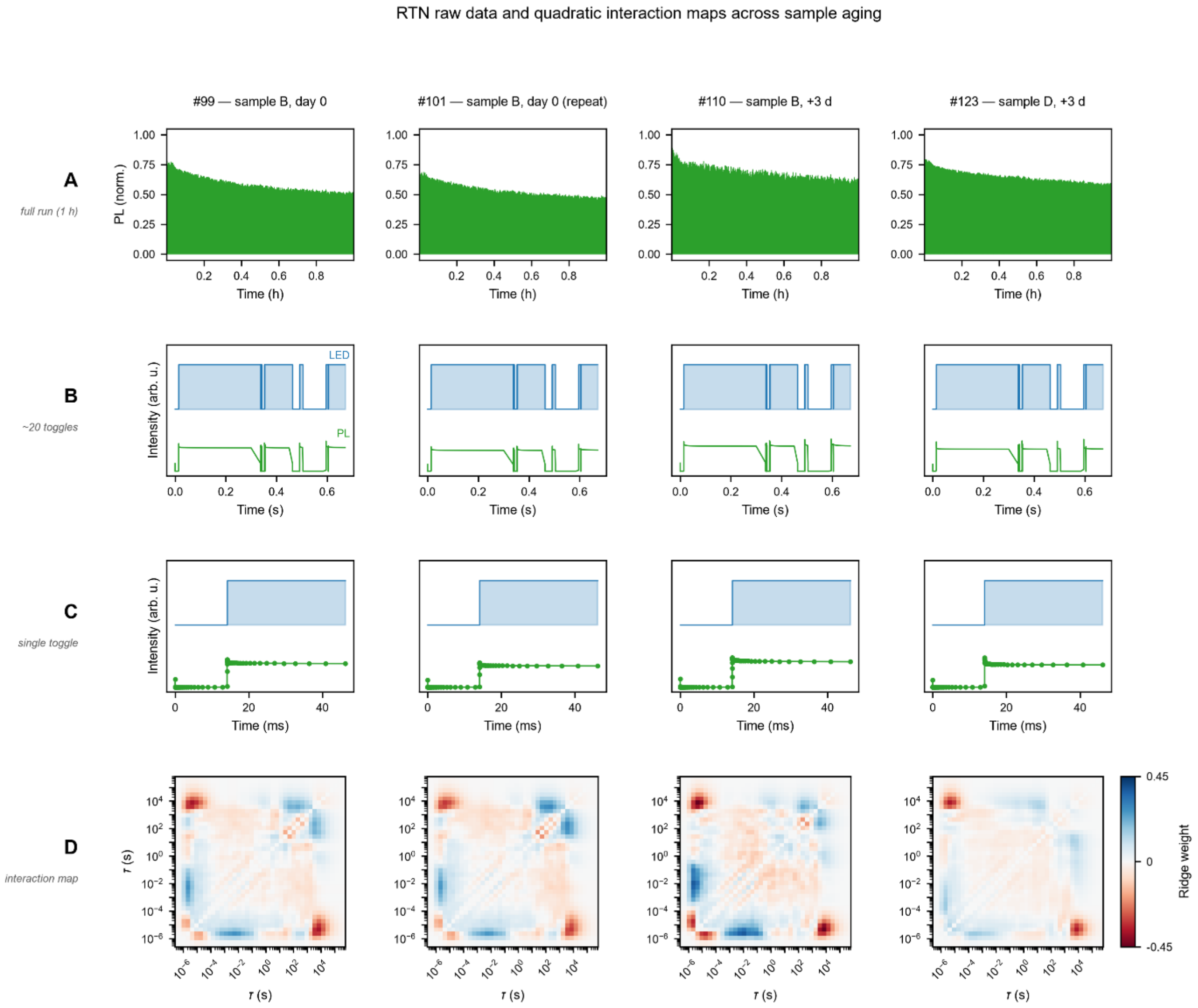

**Figure S4. Quadratic interaction maps across samples and aging**. Four 1 h random-telegraph runs: Runs 99, 100: The same sample on two different spots, directly after each other. Run 110: The same sample, after 3d in air. Run 123: A second sample after 3d in air. **A** Normalized PL over the full run. **B** LED state and PL for ~20 consecutive switching events. **C** LED state and PL around a single switch-on. **D** Quadratic interaction maps fitted to each run. While there are small differences, the overall transient behavior and main characteristic interactions stay consistent between different samples and aging states.

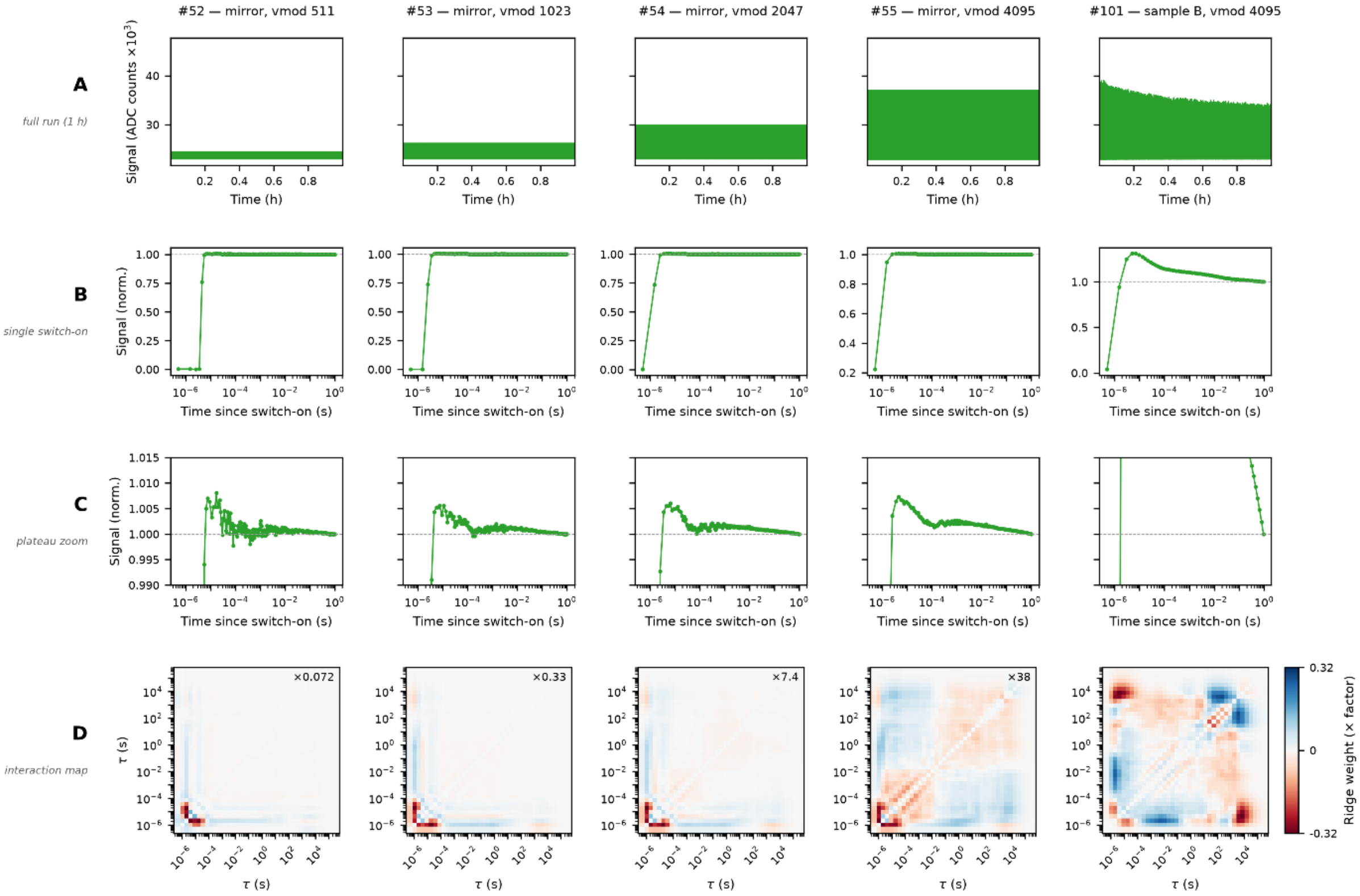

**Figure S5. Instrument response compared with the sample response**. Four 1 h random-telegraph runs taken with a mirror in place of the sample and without spectral filters, at increasing LED drive. This is compared to the response of the sample at full drive (#101). **A** Raw signal in ADC counts over the full run. B: Normalized signal after a single switch-on. **C** Zoom on the plateau of B. **D** Quadratic interaction maps (ridge weights of pairwise products of the illumination-history features, $\tau$ x $\tau$) for each run, each scaled by the factor shown in the panel. While the IRF amplitude stays below 0.5% in all cases, at lower drive strength there is a strong non-linear interaction, likely caused by the switching dynamics of the LED. At high drive strength this is overcome, making the maximum interaction of the instrument response function 38x weaker than the sample response. This drive strength was therefore chosen for all experiments.

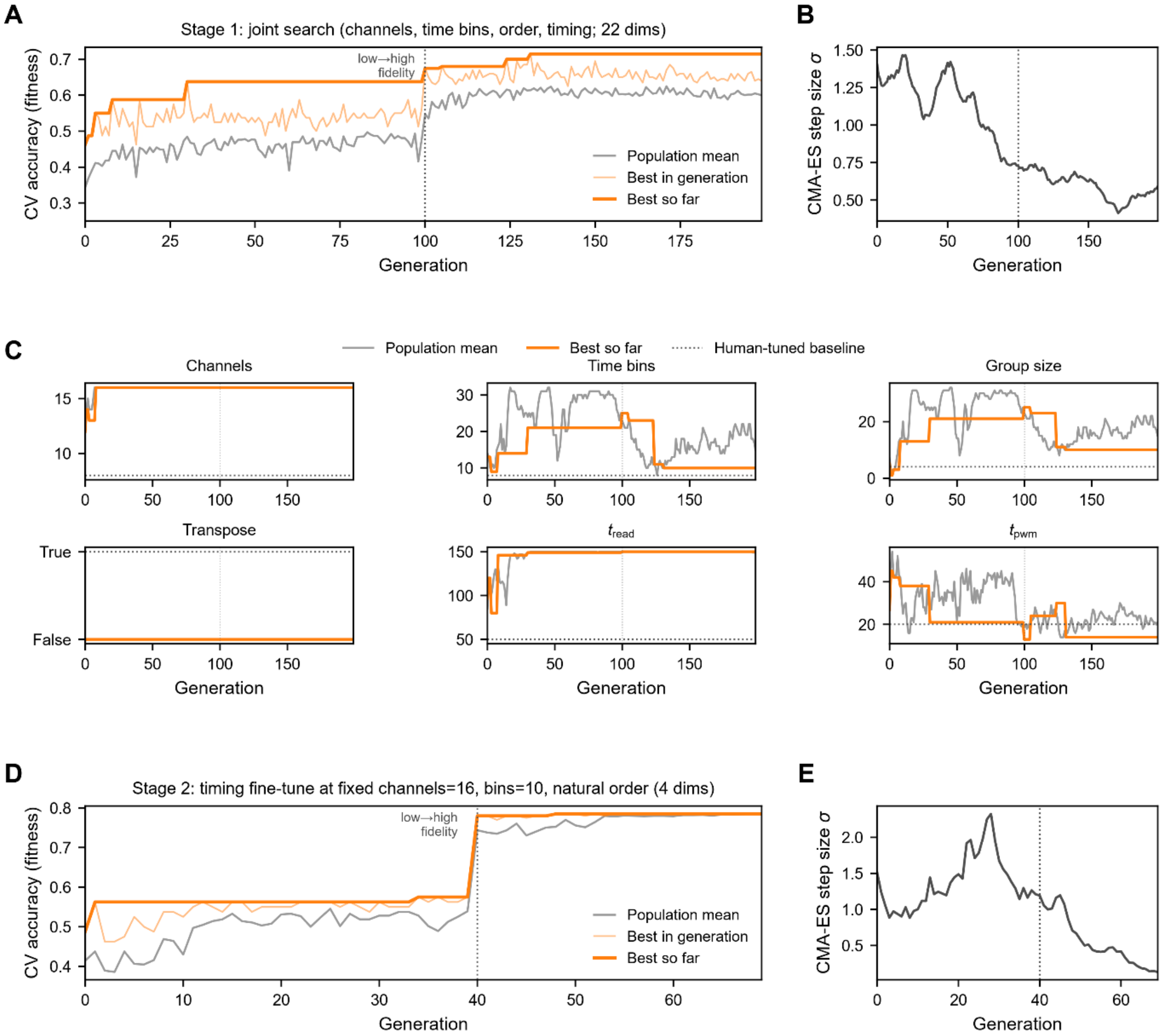

**Figure S6. Evolutionary optimization of the speech-task encoding in simulation**. **A** Cross-validated accuracy (fitness) per generation of the CMA-ES joint search over channels, time bins, burst order and timing (22 parameters): population mean, best in generation and best so far. The dotted line marks the switch from the low- to the high-fidelity objective. **B** CMA-ES step size $\sigma$ per generation. **C:** Evolution of the individual encoding parameters (channels, time bins, group size, transposition between channels and time-bins) in the same search, compared with the hand-tuned baseline (dotted). **D** Second-stage timing fine-tune (4 parameters) at fixed channel number, time-bin number and burst order, shown as in A. **E** CMA-ES step size $\sigma$ in the second stage.